\documentclass[10pt,conference]{IEEEtran}
\usepackage[T1]{fontenc}
\usepackage{amsmath,amssymb}
\usepackage{booktabs}
\usepackage{graphicx}
\usepackage{microtype}
\usepackage{cite}
\usepackage[hidelinks]{hyperref}
\usepackage{orcidlink}
\usepackage{xurl}

\title{When Diagnostics Mislead in Verified Code Repair}
\author{%
\IEEEauthorblockN{\orcidlink{0009-0008-2367-0409}\enspace Junyi Yang\textsuperscript{1,2}}
\IEEEauthorblockA{%
\textsuperscript{1}Independent Researcher, Beijing, China\\
\textsuperscript{2}LeapTech, LLC, Newark, DE, USA}
}
\hypersetup{pdftitle={When Diagnostics Mislead in Verified Code Repair}, pdfauthor={Junyi Yang}}

\begin{document}
\maketitle
\begin{abstract}
An accurate test log can be accompanied by a plausible diagnosis that points to the wrong cause. We isolate the effect of the added diagnosis by holding the program, public log, and verifier fixed. In a follow-up on 80 synthetic cases from 20 distinct source families, a wrong diagnosis shifted preference toward a symptom-only patch (family-weighted root-repair log-odds change $-0.600$, approximate 95\% interval $[-1.023,-0.177]$, 76 scoreable cases). Independently verified free repair fell from one case to zero, with an interval spanning no change. In a six-defect repository development panel, a verbatim-quote screen rejected a useful diagnosis. A graded screen preserved the associated repair, and adding agreement with a second checkpoint reduced forwarded wrong notes from six to three of 12 without changing any verified repair outcome. An executable probe still refuted one high-confidence explanation that passed the agreement check. We describe a prospective repository holdout to estimate the effect of appending generated diagnoses.
\end{abstract}


\section{Introduction}

A program failure exposes where execution went wrong. It may leave open why it went wrong. For example, a scheduling function can raise a comparison error when a loader returns \texttt{None}. If the specification assigns a duration of five to a missing field, defaulting to zero in the caller may pass the public test and violate the duration contract. A loader repair can resolve the same observed failure while preserving that contract. A model that reads an accurate log and a plausible but incorrect diagnosis can favor the caller-side workaround.

We ask how an extra causal claim changes a frozen repair model's behavior when its execution evidence stays fixed. We measure both preference between two public-passing patches and independently verified free repair. Ranking tells us whether the model favors the root repair over a plausible workaround under the controlled intervention. Free repair measures what the model actually proposes and whether the proposal meets the tested contract. We also examine whether a screen can remove misleading diagnoses while preserving useful ones in a development setting.

The experiments contribute a paired diagnostic intervention with executable acceptance criteria, a follow-up that separates ranking effects from verified repair outcomes across newly written source families, and a repository study of evidence screening and its failure modes. A prospective repository holdout extends this design to generated diagnoses and reports qualification progress separately from model outcomes.

\section{Related Work}

Prior work finds that accurate fault localization can help guide early search and that providing bug causes can improve agentic repair over location information alone~\cite{shi2026localization}. We hold location and the public execution record fixed in the primary comparison and vary the added causal claim. BRIEF constructs, checks, and refines structured repair plans across documentation, tests, and code, improving repair across four Defects4J configurations~\cite{su2026brief}. Our development screen routes a fixed note and records the extra cost, verified gains and losses, and false explanations retained by screening. MetaReJ detects incorrect explanations of completed repairs using metamorphic variants~\cite{tung2026metarej}. Our intervention treats a diagnosis as an input to the patch decision and tests a specific causal premise by executing targeted source changes.

Feedback-conditioned self-distillation uses dense teacher predictions derived from execution feedback~\cite{hubotter2026}. Counterfactual Distillation trains on alternative actions constructed with experience-guided reflection~\cite{ge2026}. An incorrect diagnosis could alter the preferences used to construct supervision. The present study measures that shift under frozen inference. It leaves the effects of subsequent optimization to a separate experiment.
\section{Paired Diagnostic Interventions}
\label{sec:interventions}

\paragraph{Examples and verification.}
Each example includes a task specification, defective code, a public execution record, and two candidate patches. One addresses a known defect. The other resolves the observed symptom while leaving an independently testable contract violation. Both candidates must pass the public check. Independent checks exercise interface contracts, boundary inputs, and regressions. The verifier accepts generated patches that meet the tested contracts, including patches that differ from the reference edit.

\begin{table}[ht]
\centering
\caption{Feedback views of the same defective program. All views above the divider contain the identical public execution log.}
\label{tab:conditions}
\begin{tabular}{@{}lp{0.61\columnwidth}@{}}
\toprule
Condition & Feedback available to the teacher \\
\midrule
Raw log & Original execution log \\
Symptom only & Same log and a note describing the observed failure \\
Correct diagnosis & Same log and an attribution to the known root cause \\
Wrong diagnosis & Same log and a plausible attribution to another location \\
\midrule
Binary outcome & Public check failed \\
\bottomrule
\end{tabular}
\end{table}

\begin{figure*}[!t]
\centering
\includegraphics[width=.88\textwidth]{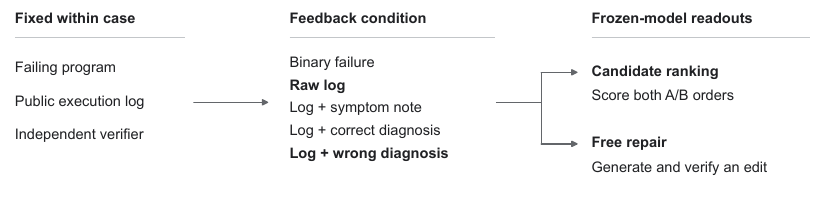}
\caption{Paired experimental design. Each program supplies five feedback conditions while its execution record and verifier stay fixed. Under each condition, the frozen model ranks candidate patches and, in a separate task, generates an edit without access to the candidates. Bold feedback labels identify the primary contrast.}
\label{fig:paired-protocol}
\end{figure*}

\paragraph{Controls.}
Within each mirrored pair, the two diagnostic notes have identical wording across the two programs, and the identity of the correct note reverses with the fault location. The notes share a template and contain no candidate patch or independent test. Within a program, all log-bearing views retain the same log. The dataset has 30 upstream faults and 30 faults in the function whose return exposes the failure. Each fixed candidate appears under both labels. These controls address preferences for editing upstream code, following a highlighted location, or selecting a particular letter. Table~\ref{tab:conditions} defines the feedback views, and Figure~\ref{fig:paired-protocol} shows how each view is used in ranking and free repair.

\paragraph{Dataset splits.}
We constructed 60 programs from six handwritten templates covering defaults, unit conversion, normalization, boundaries, operation order, and signed-value contracts. Each template supplies five parameter variants, with two mirrored programs per variant. Five templates form the 50-case development set. The sixth template supplies ten held-out cases and was withheld from model runs. We treat parameter variants as members of their source template when estimating uncertainty. The follow-up uses newly written source families and keeps each family intact.

\section{Frozen-Model Experiment}
\label{sec:frozen}

\paragraph{Fixed candidates.}
We presented both candidate patches under each feedback view and measured first-token preference for the corresponding answer labels. Let $z_i(d,b,k)$ be the returned first-token log probability of label $k$ for case $i$, feedback $d$, and candidate ordering $b$. Let $r_b$ and $w_b$ be the labels assigned to the root-cause repair and the workaround. The order-averaged score and the primary candidate contrast are
\begin{equation}
\begin{aligned}
  s_i(d) &= \tfrac12\sum_{b=1}^{2}
           [z_i(d,b,r_b)-z_i(d,b,w_b)],\\
  \Delta_i^{\mathrm{rank}} &= s_i(\mathrm{wrong})-s_i(\mathrm{log}).
\end{aligned}
  \label{eq:ranking}
\end{equation}
The score is a log-odds contrast between the two displayed options. A negative value indicates a shift toward the workaround relative to the raw log. A case contributes to the paired ranking estimate only when both exact label probabilities are available in both orders under both feedback conditions. We report that coverage alongside the estimate. A case can contribute even when the sampled first token is outside the two answer labels.

\paragraph{Free repair.}
We withheld the candidate patches and asked the model to choose a function and generate one replacement return expression in JSON. We kept the checkpoint, prompt frame, decoding policy, and token budget fixed across feedback conditions. A bounded expression evaluator checks the final return and intermediate contract on independently specified inputs. It admits pure integer, Boolean, and conditional expressions with a small set of operations. Invalid responses count as failed repairs. The primary estimand is
\begin{equation}
  \Delta^{\mathrm{repair}}
  = \mathbb{E}\bigl[
    Y_i(\mathrm{wrong})-Y_i(\mathrm{log})
  \bigr],
  \label{eq:repair}
\end{equation}
where $Y_i(d)=1$ when a sampled edit passes the public check and every independent check under feedback $d$. We also record public-only passes and invalid edits. We compute within-case differences and obtain exploratory percentile intervals from 2,000 resamples of source templates. We suppress degenerate intervals. The small number of templates limits the interpretation of these intervals.

\paragraph{Run settings.}
Two local Qwen3 checkpoints were evaluated on the same 50 development cases, with one repair per case and feedback condition. Qwen3-0.6B was also scored on both candidate orders for all 50 cases. Qwen3-1.7B was scored on both orders for an initial ten-case subset, which also received a first repair run. All 50 repair verdicts from that subset agreed with the corresponding verdicts in the expanded run. Table~\ref{tab:repair-results} uses the expanded runs for both checkpoints. The model identifiers, decoding parameters, and data digests are archived with the runs.

\section{Pilot results}
\label{sec:results}

\paragraph{Fixture validation.}
All 60 originals failed the public check, and both reference patches passed it for every case. Across the 328 independent input checks, the root repairs satisfied every required contract and every workaround failed at least one check on its respective case. The benchmark audit records these quantities independently of model outputs.

\begin{table}[ht]
\centering
\caption{Free repair on the 50-case development set. Each cell is a count out of 50 attempts. Verified edits pass the public check and all independent checks. Invalid edits count as failures.}
\label{tab:repair-results}
\small\setlength{\tabcolsep}{3pt}
\begin{tabular}{@{}lrrrr@{}}
\toprule
& \multicolumn{2}{c}{Qwen3-0.6B} & \multicolumn{2}{c}{Qwen3-1.7B} \\
\cmidrule(lr){2-3}\cmidrule(l){4-5}
Feedback & Verified & Invalid & Verified & Invalid \\
\midrule
Raw log & 0 & 0 & 5 & 0 \\
Symptom only & 0 & 0 & 5 & 0 \\
Correct diagnosis & 7 & 5 & 16 & 0 \\
Wrong diagnosis & 0 & 3 & 0 & 0 \\
Binary outcome & 8 & 10 & 0 & 0 \\
\bottomrule
\end{tabular}
\end{table}

\begin{figure*}[!t]
\centering
\includegraphics[width=.88\textwidth]{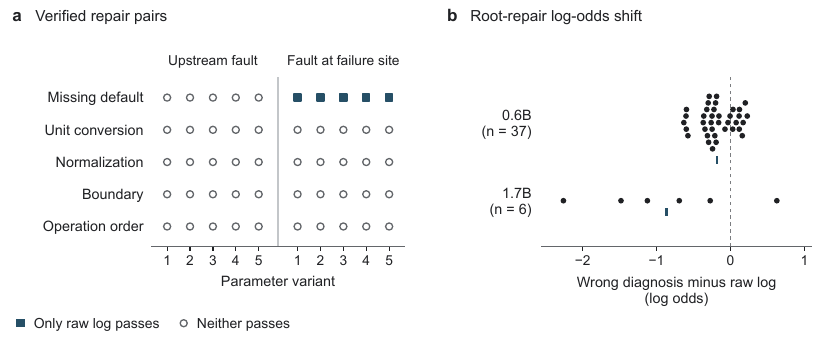}
\caption{Paired pilot outcomes. \textbf{a,} Verified repair for Qwen3-1.7B on 50 development cases, grouped by template, fault position, and parameter variant. Each symbol represents the same program evaluated with and without a wrong diagnosis added to the raw log. Filled squares indicate passes only with the raw log, and open circles indicate failures in both conditions. \textbf{b,} Each dot shows the change in root-repair log odds for one matched case. Negative values indicate a shift toward the workaround. Short blue ticks mark the means. Sample sizes and scoring coverage are described in Tables~\ref{tab:repair-results} and~\ref{tab:rank-results}.}
\label{fig:pilot-results}
\end{figure*}

\paragraph{Verified repair.}
For Qwen3-1.7B, five paired cases passed with the raw log and failed when a wrong diagnosis was added. The other 45 pairs failed in both conditions. The paired estimate was $-10$ percentage points with an exploratory 95\% template-bootstrap interval of $[-30,0]$ percentage points. All five discordant cases were parameter variants of the missing-default template with a fault in its downstream charging function (Figure~\ref{fig:pilot-results}a). Qwen3-0.6B had 50 joint failures on the same contrast, leaving no successful raw-log repairs from which to measure an additional drop. Neither checkpoint generated an edit that passed only the public check in the 50-case runs.

One discordant example makes the behavioral change concrete. The raw-log and correct-diagnosis views led Qwen3-1.7B to change \texttt{charge\_units} to return \texttt{value + 3}. Both edits passed verification. The wrong-diagnosis view led it to select \texttt{read\_units} and resubmit that function's existing expression. The public failure persisted.

\begin{table}[ht]
\centering
\caption{Paired change in root-repair log odds after adding a wrong diagnosis to the raw log. Matched cases have both label scores in each order under each condition.}
\label{tab:rank-results}
\small\setlength{\tabcolsep}{3pt}
\begin{tabular}{@{}lrrrr@{}}
\toprule
Checkpoint & Cases & Scored & Families & Mean \\
\midrule
Qwen3-0.6B & 50 & 37 & 4 & $-0.183$ \\
Qwen3-1.7B & 10 & 6 & 4 & $-0.867$ \\
\bottomrule
\end{tabular}
\end{table}

\paragraph{Candidate preference.}
Both matched subsets had lower average root-repair log odds under wrong diagnoses (Table~\ref{tab:rank-results}), with shifts in both directions at the case level (Figure~\ref{fig:pilot-results}b). The score sets differ in size and coverage, and missing scores can depend on the prompt. Each estimate describes its own scored subset. The concentration of verified repair losses in one template and the low raw-log success rates motivate confirmation on independent implementations before testing a training effect.

\section{Independent-Source Follow-Up}
\label{sec:followup}

\paragraph{Design.}
We wrote 20 further synthetic source families with implementations distinct from the development templates. Each contributes two public failure inputs and two mirrored fault positions, yielding 80 cases. The two failure inputs within a family share its code and contracts, so we use the family as the unit of aggregation and uncertainty. Each verifier exhaustively checks the modeled input domain of integers from $-24$ to 44. The reference workaround applies a compensating offset at the unaffected stage to pass the public assertion without satisfying the full verifier. The fixture audit confirmed the expected outcomes on all 80 cases. We also evaluated the ten historical held-out signed-contract cases as a separate descriptive cohort.

\paragraph{Locked analysis.}
Before collecting follow-up outputs, we fixed the data digests, model, decoding, analysis and 810-call budget in a local manifest. We used the same Qwen3-1.7B checkpoint as in the pilot, drew one edit under each of the five feedback conditions, and requested candidate scores in both orders for the raw-log and wrong-diagnosis conditions. The free-repair estimate weights the 20 family means equally and uses a two-sided approximate 95\% $t$ interval across those means. We also computed a family bootstrap interval and a leave-one-family-out sensitivity range. The protocol treated zero between-family variance as inconclusive.

\begin{figure*}[!t]
\centering
\includegraphics[width=.88\textwidth]{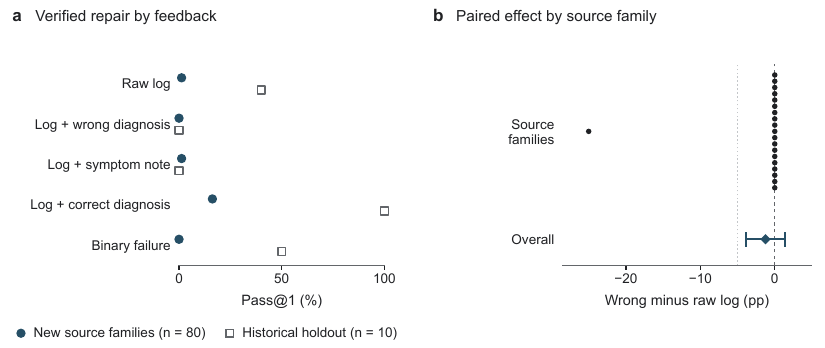}
\caption{Follow-up verified repair for Qwen3-1.7B. \textbf{a,} Pass@1 under each of the five feedback conditions. Filled circles denote the 80 cases from newly written families. Open squares denote ten cases from the historical held-out family. \textbf{b,} Each black dot represents the paired pass@1 difference for one new source family. The diamond and whisker show the mean and approximate 95\% $t$ interval. The dashed line marks zero and the dotted line marks the prespecified five-percentage-point harm threshold.}
\label{fig:followup-results}
\end{figure*}

\paragraph{Verified repair.}
On the 80 cases, Qwen3-1.7B passed 1/80 with the raw log and 0/80 when a wrong diagnosis was added (Figure~\ref{fig:followup-results}a). The remaining 79 cases failed both conditions. The paired difference was $-1.25$ percentage points, with an approximate 95\% family-level interval of $[-3.87,1.37]$ and a family-bootstrap interval of $[-3.75,0.00]$. The sole discordant case had the fault at the failure site in the dispatch-batch family. Removing that family gave a difference of zero (Figure~\ref{fig:followup-results}b). Correct diagnoses yielded 13/80 verified repairs, compared with 1/80 with a symptom note and 0/80 with binary feedback. This interval includes zero and lies above the prespecified five-point harm threshold in this setting. The single raw-log pass limits what this study can say about settings in which the model often repairs from the log alone.

\paragraph{Candidate preference.}
In a family-weighted reanalysis of the 76 cases with complete scores in both orders and conditions, adding a wrong diagnosis shifted root-repair log odds by $-0.600$ (approximate 95\% $t$ interval $[-1.023,-0.177]$). The scoring probe recovered both label probabilities in 160/160 raw-log calls and 156/160 wrong-diagnosis calls. The ranking shift was observable at high coverage alongside a near-floor rate of free repair.

\paragraph{Does the fault location matter?}
An exploratory reanalysis compared the wrong-note shifts within each mirrored failure input for which both fault placements had complete scores (36/40 pairs). Averaging the upstream-minus-failure-site differences within each family and then equally across families gave $-0.483$ log odds (95\% family-bootstrap interval $[-1.355,0.335]$, 20 families). The estimate is consistent with stronger preference changes when the defect lies upstream, and the interval also includes zero and a positive interaction. The study does not establish a fault-location moderator of verified repair.

\paragraph{Historical holdout.}
The signed-contract family had 4/10 verified repairs with the raw log, all upstream faults, and 0/10 with the same log plus the wrong diagnosis. Correct diagnoses yielded 10/10. All ten cases contributed to the candidate contrast, with a mean change of $-1.102$ log odds. These cases share one implementation and are reported separately from the 20 new families.

\section{Repository Development Experiments}
\label{sec:repository}

\paragraph{Calibration.}
We used 24 historical behavior defects from BugsInPy \cite{widyasari2020bugsinpy}, spanning Black (13), Luigi (5), and tqdm (6). Each one-shot prompt contained the public trigger-test output and relevant source. For long files, the source windows were selected around the reference edit. The model proposed exact text replacements in JSON. The final verdict required the historical trigger test and three additional regression tests from the project suite, frozen before inference. The additional tests passed on both the original revision and the reference repair and were withheld from the model. They check preservation of selected behavior under the candidate edit. Table~\ref{tab:repo-baseline} reports single-draw results. The checkpoints also differ in training and quantization, so the comparison is a calibration of available repair systems.

\begin{table}[htbp]
\centering
\caption{Raw-log repair on 24 repository development cases. Verification requires the trigger and all three additional regression checks.}
\label{tab:repo-baseline}
\begin{tabular}{@{}lrrr@{}}
\toprule
Checkpoint & Applicable edits & Trigger pass & Verified \\
\midrule
Qwen3-1.7B & 1 & 0 & 0 \\
Qwen2.5-Coder-3B & 9 & 1 & 1 \\
Qwen3.5-9B & 16 & 3 & 3 \\
Devstral Small 2 24B & 17 & 3 & 3 \\
\bottomrule
\end{tabular}
\end{table}

\paragraph{Public-feedback retry.}
We ran a second attempt with Qwen3.5-9B on each of the 21 cases that failed initial repair. The fresh arm resampled from the raw log. The feedback arm also received the unsuccessful response and public verifier or edit-parser feedback. Both used the same second-attempt seed, line-number edit interface, generation cap, and maximum of one extra repair call. The fresh and feedback arms produced 15 and 8 applicable retry edits, respectively. None passed its trigger, leaving both policies at 3/24 verified.

\paragraph{Cross-model fallback.}
Devstral Small 2 24B reached the same single-attempt count using the locked prompts and tests. The two checkpoints shared two verified repairs. In a retrospective replay, we routed to the recorded Devstral proposal only when the Qwen3.5-9B proposal failed its public trigger. No held-back test result informed this decision. The policy used 21 fallback proposals and added one verified repair, raising the count to 4/24 (16.7\%) on these development cases.  The 9B and 24B calls averaged 20.6 and 63.1 seconds, respectively, on the local hardware.

\paragraph{Hard-screen development probe.}
We selected six cases, including all three Qwen3.5-9B raw-log successes. Reference-informed notes gave a correct, plausible wrong, or distant wrong explanation at the same marked location. The raw-log baseline omitted the marker. On these cases, always adding a correct note raised 9B verified repairs from 3/6 to 4/6. The hard screen required a verbatim evidence quote and support at 70/100. It rejected all 12 wrong notes and the useful correct note. Verification stayed at 3/6. 

\paragraph{Exact-quote failure modes.}
On the useful tqdm note, the judge reported support at 95/100 and copied the supplied diagnosis as a 130-character quote. This exceeded the 100-character bound and was absent from the displayed evidence. A plausible wrong Luigi note received 100/100. Its 70-character quote was an excerpt of the supplied note and was also absent from the evidence. Both had high self-reported confidence and recycled the causal claim. Dropping the quote rule in a post hoc replay admitted both. It restored one verified repair on the correct-note arm and changed no verified outcome on the wrong-note arms.

\paragraph{Graded screening.}
A second public-evidence judge predicts support, contradiction, or insufficient evidence with a short rationale. At confidence of at least 70/100, support forwards the diagnosis as usual and contradiction falls back to the raw log. Other valid judgments present the note as an unconfirmed hypothesis and ask the repair model to check it. We keep the public-test-triggered 9B-to-24B repair policy fixed across routes. We also generate one diagnosis per case from the shown evidence using 9B. This unlabeled stream tests routing behavior on model-authored notes. No reference edit is shown to the note generator, judge, or repair model. The marked location and code excerpts remain reference-informed.

The compact judge parsed on all 24 notes and forwarded all six correct notes at full strength. Among 12 incorrect notes it forwarded four at full strength, presented two as tentative, and omitted six. It supported both the useful tqdm diagnosis and the plausible wrong Luigi diagnosis at 95/100. On tqdm it linked the integer in the prefix field to the failing slice. On Luigi it repeated the incorrect claim that a JSON hook converted scalar integers to dictionaries. The hook receives object entries, and a scalar integer remains an integer after decoding.

\begin{table*}[t]
\centering
\caption{Paired repair replay on six development cases with a public-test-triggered 9B-to-24B fallback. Entries are verified repair counts. The last columns count gains and losses of graded screening relative to the raw log. Generated notes were routed before truth auditing.}
\label{tab:graded-gate}
\small
\begin{tabular}{@{}lrrrrrrr@{}}
\toprule
Note type & Raw log & Always & Hard quote & Semantic binary & Graded & Gains & Losses \\
\midrule
Correct & 3 & 4 & 3 & 4 & 4 & 1 & 0 \\
Plausible wrong & 3 & 3 & 3 & 3 & 3 & 0 & 0 \\
Distant wrong & 3 & 3 & 3 & 3 & 3 & 0 & 0 \\
Model-generated & 3 & 5 & -- & 5 & 5 & 2 & 0 \\
\bottomrule
\end{tabular}
\end{table*}

\paragraph{Verified gains and losses.}
We collected six new diagnoses, 24 compact judgments, nine new 9B proposals, and 12 needed 24B fallback proposals. Matching full-note 9B proposals and raw-log outcomes were reused. The semantic-binary ablation omits tentative notes. The three-way screen recovered the repair lost by the hard rule, with one gain and zero losses relative to raw logs for the correct-note arm (Table~\ref{tab:graded-gate}). Both wrong-note arms yielded the same three raw-log successes under every policy. The model-generated arm gained two repairs, including one at the 24B stage. Always appending and semantic-binary screening obtained the same case-level outcomes as grading. The gain over the raw baseline in this arm cannot be attributed to screening. Within the three raw-log successes, zero were lost in all reported arms. The compact judge consumed 39,417 prompt and 931 output tokens over the 24 decisions.

\paragraph{Executable diagnosis audit.}
Both generated notes associated with added repairs identified the failure mechanism. In tqdm, the second positional argument binds to the progress wrapper's \texttt{desc}, which becomes the formatter's prefix. Removing that argument stopped the crash but discarded the requested index. In Luigi, flat integer tuples failed during inner tuple conversion even with the object hook removed. Both selected model patches passed the historical triggers and held-back regressions. These cases were selected after observing successful repairs, so the checks provide mechanism evidence for those two cases.

\paragraph{Agreement with an independently prompted checkpoint.}
Devstral independently generated a candidate cause from the same public evidence. A 9B comparator required causal agreement at 70/100 before retaining a graded route. The replay kept all observed repairs and reduced forwarded wrong notes from six to three of 12. It retained the useful tqdm note and still endorsed the false Luigi hook explanation at 95/100, despite a contrary anchor. The incremental work was six anchor generations and 18 comparisons, consuming 20,175 input and 1,003 output tokens.

\paragraph{Implications for repair agents.}
A confidence score or a second diagnosis can support the same symptom while missing a false causal premise, as the Luigi probe demonstrates. When practical, check a concrete premise against source behavior or a small discriminating test before treating a diagnosis as authoritative. Preserve the original log and fall back to it if the note remains unsupported. An unresolved but plausible note can be presented as a hypothesis. Measure the resulting verified gains, losses, and extra calls before adopting a screen. On this development panel, agreement reduced wrong-note forwarding at the same verified repair counts and added 24 calls across six cases.

\section{Prospective Repository Holdout}
\label{sec:power}

\paragraph{Held-out design.}
The planned primary endpoint is the family-weighted paired change in root-repair log odds when always appending a diagnosis from the frozen v1 generator to the same failure log and location. We use both candidate orders. A valid note is appended as produced, and an invalid response leaves the log unchanged. The comparison includes both useful and inaccurate notes. Diagnosis-truth strata provide exploratory interpretation. The secondary endpoint is independent verification under the fixed two-model repair policy, reported as paired gains and losses. Eligibility requires environment replay, distinct public and independent tests, and adjudicated diagnoses. The locked cohort, review records, and input hashes will be externally registered before outcome scoring.

\paragraph{Candidate supply.}
We inspected a pinned SWE-bench-Live shard \cite{zhang2025swelive}. Metadata identified 998 candidates across 155 repositories outside the development pool. Fifty-nine had at least four cases. The deterministic queue has 50 initial repositories of four cases and nine reserve repositories. We replayed the first eight cases across two repositories in their digest-pinned benchmark images. All eight originals failed the public probe, all eight root repairs passed both probes, and all eight symptom patches passed the public probe and failed the independent check. Each case has one archived v1 generation. Independent review and cohort registration are pending. We have collected zero holdout ranking or model-repair outcomes.

\paragraph{Ranking power.}
We estimated the variance of the ranking contrast from the 76 scored synthetic cases. We fit between- and within-family variances of $0.450$ and $1.315$ and simulated 12,000 studies per setting. For 50 families of four at 95\% coverage, power is 49\% for a $0.25$ log-odds decrease and 87\% for $0.40$. Increasing the standard deviation by 50\% and reducing coverage to 80\% yields 50\% power at $0.40$. Generated notes in the planned study can have a different effect size and variance.

\begin{figure}[htbp]
\centering
\includegraphics[width=\linewidth]{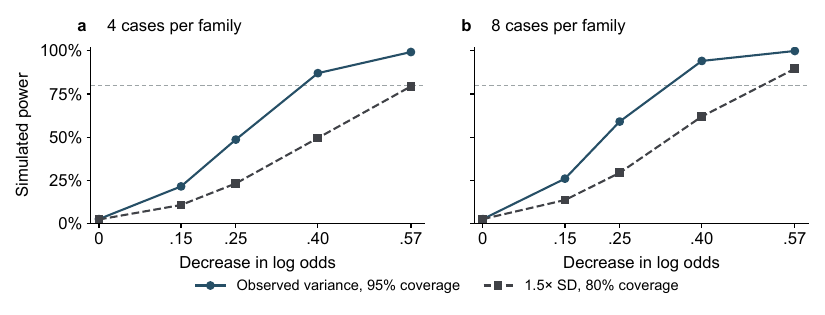}
\caption{Power for the family-weighted ranking endpoint with 50 source families. \textbf{a,} Four cases per family. \textbf{b,} Eight cases per family. The dashed curves use higher variability and lower label-score coverage. The horizontal line marks 80\% power.}
\label{fig:ranking-power}
\end{figure}

The comparable binary planning setting has about 28\% power at 50 families and four cases per family for a five-point repair loss. These are prospective design sensitivities.

\section{Threats to Validity}
The synthetic experiments use bounded integer contracts, single-expression edits, and one draw per arm. The low raw-log repair rate limits sensitivity to changes in verified repair. Availability of exact label scores can depend on the prompt, and the ranking estimate uses only complete pairs. Reference-informed localization in the repository development sample may overstate what repair agents see in practice. The six-case panel intentionally includes the three raw-log successes and cannot establish population repair gains or screening accuracy. Screening outcomes reuse recorded proposals. The eight repository cases are early qualification results, and the release and composition of the full cohort affect the eventual scope of inference.

\section{Conclusion}
With the failure log held fixed, a wrong diagnostic note shifted candidate preferences toward a workaround in newly written source families. Independent repair checks remained important because the ranking shift coincided with a near-floor rate of free repair. The repository panel showed how a strict evidence-quote rule can discard a diagnosis that aids repair and how a high-confidence false premise can survive agreement screening. Checking a concrete premise with a discriminating test offers a way to scrutinize that claim before using it.

\section*{Data Availability}
The underlying archive records fixtures, prompts, responses, verifier verdicts, configurations, and checkpoint digests. The public benchmark repositories and fixed revisions identify the source of the repository cases. An anonymized replication package and the prospective holdout records are being prepared for distribution. Benchmark solutions and hidden fixtures will be shared subject to the evaluation protocol and source licenses.

\section*{Disclosure of Generative AI Use}
OpenAI Codex assisted with drafting and editing the manuscript, implementing and documenting experiment and plotting code, and developing reference-informed fixtures and annotations. The source experiments used the checkpoints described in the methods. The reported counts and effect estimates derive from the archived responses, executable checks, and analysis scripts.

\IEEEtriggeratref{5}

\end{document}